\documentclass[aps,prb,twocolumn,superscriptaddress]{revtex4-2}

\usepackage{graphicx}
\usepackage{mathrsfs}
\usepackage{bm}
\usepackage{amsmath}
\usepackage{color}
\usepackage{dcolumn}
\usepackage{epstopdf}
\usepackage{dsfont}
\usepackage{amssymb}
\usepackage{tabularx}
\usepackage{array,ulem}
\usepackage{float}
\usepackage{colordvi}
\usepackage{verbatim}
\usepackage{hyperref}

\hypersetup{
colorlinks=true,
linkcolor=blue,
filecolor=blue,
urlcolor=blue,
citecolor=blue,
}

\begin{document}

\title{Orientation-selective helical edge states in {a $\mathcal{PT}$-symmetric antiferromagnet with hidden $d$-wave spin polarization}
}

%\title{Orientation-selective helical edge states in $\mathcal{PT}$-symmetric antiferromagnets with $d$-wave staggered exchange}

%\title{Orientation-selective helical edge states in compensated altermagnets
%}

\author{Lizhou Liu}
\affiliation{International Center for Quantum Materials, School of Physics, Peking University, Beijing 100871, China}

\author{Cheng-Ming Miao}
\affiliation{International Center for Quantum Materials, School of Physics, Peking University, Beijing 100871, China}

\author{Ying-Tao Zhang}
\affiliation{College of Physics, Hebei Normal University, Shijiazhuang 050024, China}

\author{Qing-Feng Sun}
\email[Correspondence author:~~]{sunqf@pku.edu.cn}
\affiliation{International Center for Quantum Materials, School of Physics, Peking University, Beijing 100871, China}
\affiliation{Hefei National Laboratory, Hefei 230088, China}

\date{\today}

\begin{abstract}

We demonstrate orientation-selective helical edge states in
{a $\mathcal{PT}$-symmetric antiferromagnetic bilayer with hidden $d$-wave spin polarization, constructed from two coupled Dirac semimetal layers with opposite layer-dependent staggered exchange fields}.
Interlayer coupling opens a bulk gap and drives the bilayer system into a quantum spin Hall phase.
{An in-plane $d$-wave staggered exchange field then reconstructs} the symmetry-sector topology and redistributes the Berry curvature in momentum space, producing inequivalent projections onto orthogonal boundaries. Consequently, gapless helical edge states survive only for one boundary orientation.
{Rotating the in-plane Néel vector switches the preferred transport direction, providing a route toward reconfigurable helical edge transport.}

\end{abstract}

\maketitle

\section{Introduction}

Helical edge states are a defining feature of two-dimensional quantum spin Hall insulators~\cite{Kane2005QSH,Kane2005Z2,Bernevig2006, Konig2007,Liu2025QSH,Hasan2010,Qi2011,Qiao2011QSH}.
They consist of counterpropagating boundary modes whose bulk topology can be characterized by the \(\mathbb{Z}_2\) index
~\cite{Kane2005Z2,Fukui2007}, spin Chern number~\cite{Sheng2006,Prodan2009,GonzalezHernandez2025}, or
crystalline-symmetry-resolved invariants such as the mirror Chern number~\cite{Chiu2013,Shiozaki2014,Antonenko2025}.
These global invariants are obtained from Brillouin-zone integrals of the Berry curvature and reduce the topology of the occupied bands to a finite set of quantized indices. They therefore do not resolve how the Berry curvature and topological weight are distributed across momentum space~\cite{Wan2025}, which becomes essential when different regions of the Brillouin zone project inequivalently onto boundaries of different orientations~\cite{Yao2009,Zhang2013}.

Berry curvature can exhibit strong momentum-space inhomogeneity, as exemplified by valley Hall systems where inequivalent valleys produce boundary responses that depend on their projections onto the conserved boundary momentum and intervalley mixing conditions~\cite{Xiao2007,Martin2008,Yao2009,Zhang2013,Akhmerov2008,Li2010, Jung2011, Li2024Armchair, Noh2018,Khalifa2023}.
Such momentum-resolved topology provides a route to engineer orientation-dependent boundary transport beyond global topological indices~\cite{Qiao2011,Vaezi2013,Li2016,Zhou2021}.
Magnetic order offers a natural means of modifying Berry curvature and topological band structures~\cite{Nagaosa2010, Yu2010,Tokura2019, Qiao2010QAH,Liang2025QAH,Li2025MnBiTe}, but a momentum-independent exchange field does not by itself provide an intrinsic mechanism for selectively reconstructing topological features in different regions
of momentum space.

Conventional altermagnets provide a magnetic setting in which such momentum-selective control can arise~\cite{Smejkal2022PRXPerspective,Smejkal2022PRX}.
Their crystal-symmetry-related magnetic sublattices generate momentum-dependent exchange splitting, allowing inequivalent reconstruction of distinct regions of the Brillouin zone~\cite{GonzalezHernandez2021,Mazin2023,Liu2025DiracWeyl,Liu2026Chirality,Liu2026QAH,Roig2024,Fukaya2025}.
In conventional altermagnets, however, the same exchange mechanism lifts the bulk double degeneracy~\cite{Krempasky2024,Lee2024,Yi2025Nernst}, which is unfavorable for retaining the degenerate band structure underlying helical boundary modes.
{Beyond conventional altermagnetism, recent studies have introduced and explored hidden altermagnetism in compensated antiferromagnetic systems, where globally compensated spin polarization coexists with nonzero local spin polarization or hidden altermagnetic spin splitting in spatially distinct sectors~\cite{Guo2026,Matsuda2025,Huang2026,Zhang2026,Yang2025, Liu2026, Meier2026}. These developments highlight the possibility of retaining global band degeneracy while exhibiting nontrivial local magnetic characteristics.}
This motivates exploring momentum-dependent staggered exchange as a means of controlling the Berry curvature distribution and helical edge states while preserving the global band degeneracy.

In this work, we demonstrate that {a $\mathcal{PT}$-symmetric antiferromagnet with hidden $d$-wave spin polarization}
produces orientation-selective helical edge states without lifting the bulk double degeneracy, as illustrated schematically in Fig.~\ref{fig1}.
Starting from two decoupled Dirac-semimetal layers [Fig.~\ref{fig1}(a)], interlayer hybridization opens a bulk gap and realizes a quantum spin Hall phase characterized by opposite mirror-sector Chern numbers [Fig.~\ref{fig1}(b)].
An in-plane \(d\)-wave {staggered exchange field} preserves \(\mathcal{PT}\) symmetry while redistributing the mirror-sector Berry curvature in momentum space.
The resulting projections onto two orthogonal boundary momenta become inequivalent, yielding helical edge states along the \(x\)-oriented boundary but not along the orthogonal \(y\)-oriented boundary [Fig.~\ref{fig1}(c)].
We further map out the phase diagram and show that rotating the in-plane Néel vector switches the preferred edge orientation and reverses the anisotropic two-terminal transport.

\section{System Hamiltonian}

\begin{figure}
  \centering
  \includegraphics[width=8.7 cm]{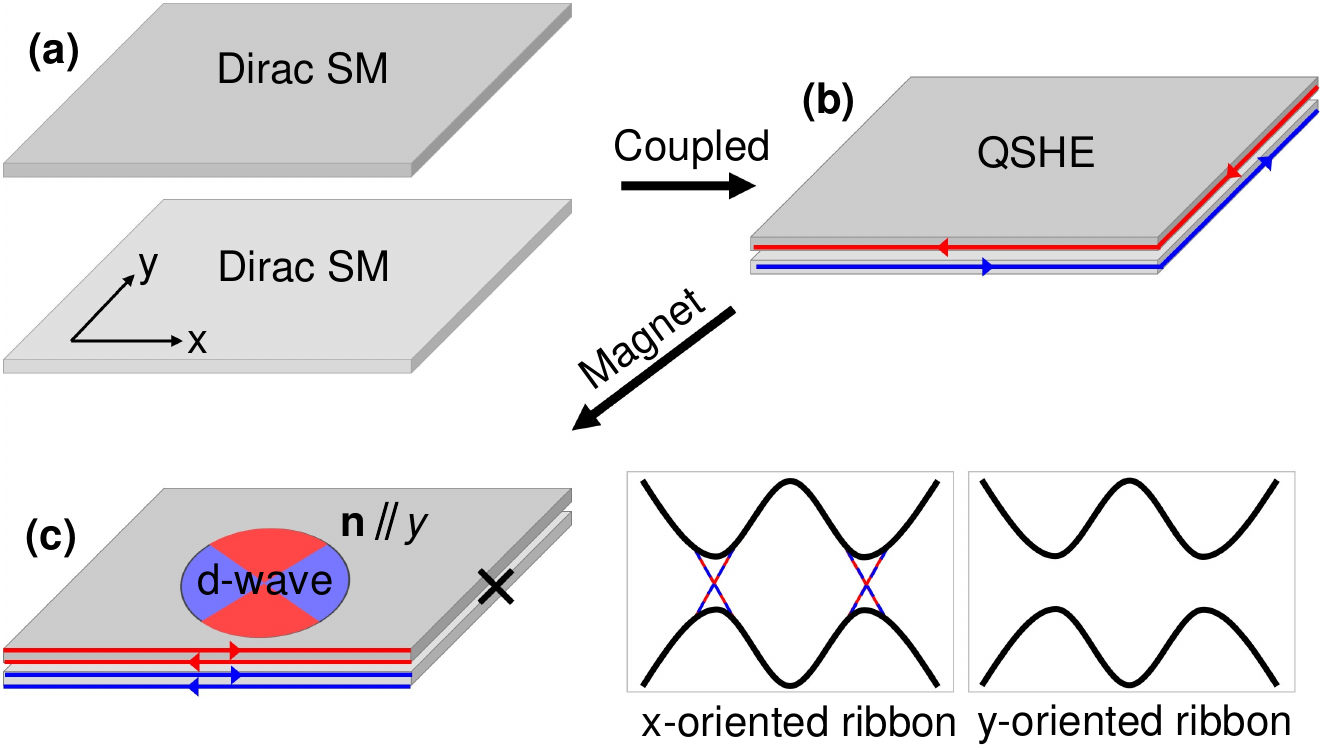}
\caption{
The schematic shows (a) decoupled Dirac semimetal (Dirac SM) bilayers,
(b) coupled bilayers with interlayer coupling inducing a quantum spin Hall effect (QSHE), and (c) coupled bilayers with
{a $d$-wave staggered exchange field}, which renders the helical edge states orientation-selective, existing along the $x$-oriented boundary but absent along the $y$-oriented boundary.
}
\label{fig1}
\end{figure}

We consider a bilayer composed of two two-dimensional Dirac semimetals with
opposite spin-orbit couplings, as illustrated in Fig.~\ref{fig1}(a).
In the absence of {the $d$-wave staggered exchange field}, the Hamiltonian is given by~\cite{Young2015}
\begin{equation}
\begin{aligned}
H_0(\mathbf{k})
=&\,
2t
\cos\frac{k_x}{2}
\cos\frac{k_y}{2}
\eta_0\tau_xs_0
\\
&+
t_{\rm so}
\eta_z\tau_z
\left(
s_y\sin k_x-s_x\sin k_y
\right)
+
t_{\perp}\eta_x\tau_0s_0 .
\end{aligned}
\label{eq:H0}
\end{equation}
Here, \(\eta_i\), \(\tau_i\), and \(s_i\) \((i=x,y,z)\) are Pauli matrices acting on the layer, sublattice, and spin degrees of freedom, respectively. The parameters \(t\), \(t_{\rm so}\), and \(t_{\perp}\) denote the strengths of the intralayer hopping, spin-orbit coupling, and interlayer hybridization.
As shown schematically in Fig.~\ref{fig1}(b), interlayer hybridization gaps the parent Dirac spectrum and realizes a quantum spin Hall phase.

As illustrated in Fig.~\ref{fig1}(c), we introduce an in-plane {\(d\)-wave momentum-dependent staggered exchange field},
\begin{equation}
H_{\rm ex}(\mathbf{k})
=
{J_{\rm ex}}
\left(
\cos k_x-\cos k_y
\right)
\eta_z\tau_z
\left(
\cos\theta\,s_x+\sin\theta\,s_y
\right),
\label{eq:HAM}
\end{equation}
where {\(J_{\rm ex}\) denotes the exchange strength and
\(\theta\) specifies the orientation of the staggered exchange
field relative to the \(x\) axis}.
The form factor $\cos k_x-\cos k_y$ describes the $d$-wave momentum dependence commonly employed in the literature to model altermagnetic exchange~\cite{Jiang2025NP,Zarzuela2025PRB}, while $\eta_z\tau_z$ implements a compensated layer- and sublattice-staggered exchange pattern.
This exchange configuration gives rise to momentum-dependent local spin polarization in the layer-sublattice sectors, whose contributions cancel in the full system, resulting in a vanishing total spin polarization. Meanwhile, the $\mathcal{PT}$ symmetry protects the twofold degeneracy of the bulk bands at every momentum~\cite{Guo2026,Meier2026}. This feature constitutes hidden $d$-wave spin polarization.

The full Hamiltonian reads
\begin{equation}
H(\mathbf{k})
=
H_0(\mathbf{k})
+
H_{\rm ex}(\mathbf{k}).
\label{eq:Htotal}
\end{equation}
For finite \(J_{\rm ex}\), time-reversal symmetry
\(\mathcal{T}=\eta_0\tau_0(i s_y)\mathcal K\)
and layer-exchange inversion symmetry
\(\mathcal{P}=\eta_x\tau_0s_0\)
are individually broken, whereas their product \(\mathcal{PT}\) remains preserved, with \(\mathcal K\) denoting complex conjugation.
Since $(\mathcal{PT})^2=-1$, the preserved $\mathcal{PT}$ symmetry maintains the double degeneracy of the bulk bands at each momentum without conventional spin splitting, rather than defining a topological invariant.
{Accordingly, our system is a $\mathcal{PT}$-symmetric antiferromagnet exhibiting hidden $d$-wave spin polarization associated with the momentum-dependent staggered exchange.}
The full Hamiltonian also preserves the mirror symmetry
\(\mathcal{M}=i\eta_x\tau_0s_z\), which enables a decomposition into two mirror sectors with eigenvalues $\pm i$ and the corresponding sector Chern characterization discussed below.
We first consider \(\theta=\pi/2\) to establish the mechanism of the orientation-selective helical edge states.

\section{Coupling-induced quantum spin Hall phase}

\begin{figure}[h]
  \centering
  \includegraphics[width=8.7 cm]{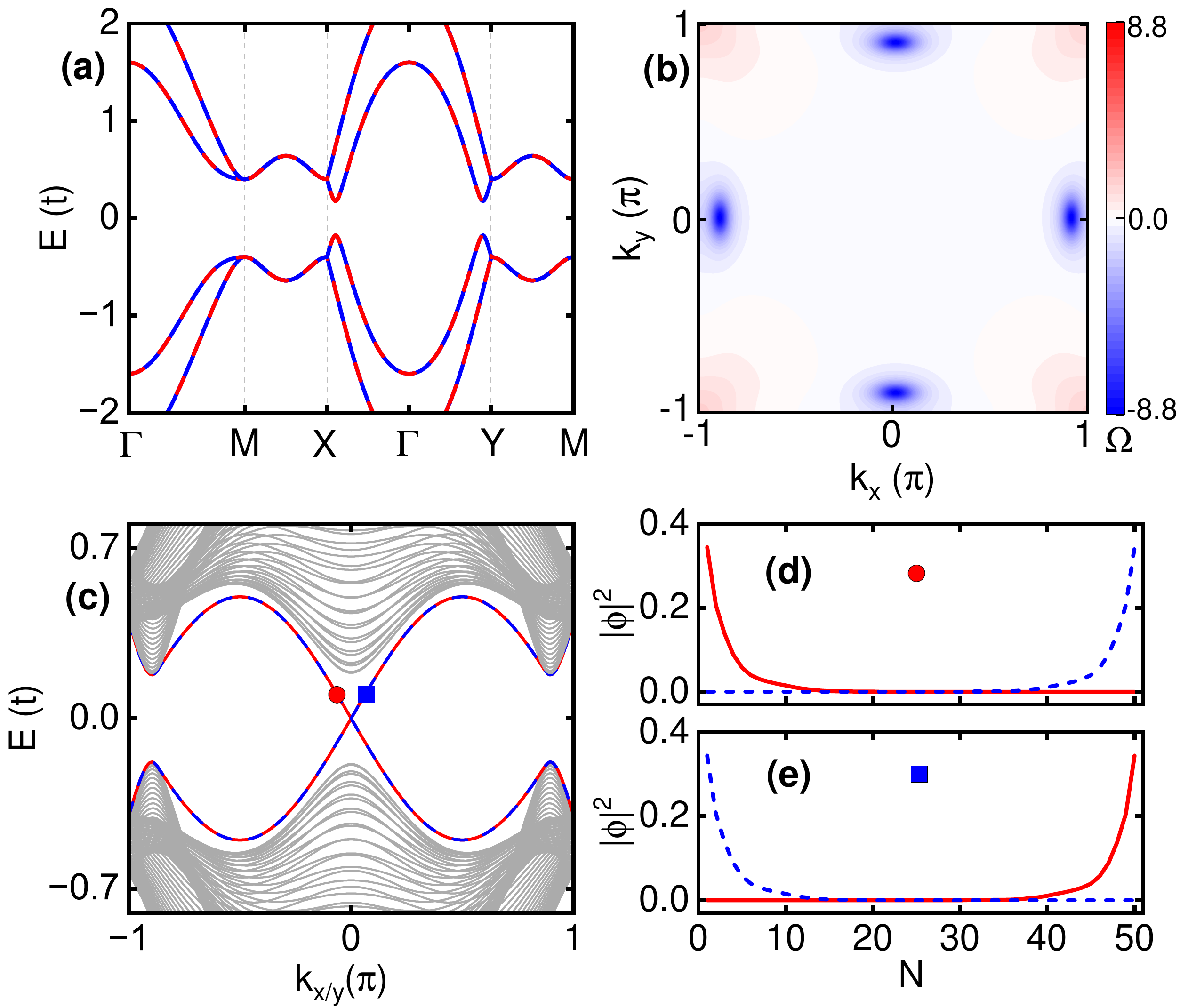}
  \caption{
(a) Bulk band structure of the coupled Dirac semimetal bilayer.
The red and blue curves denote the two mirror sectors with eigenvalues \(+i\) and \(-i\), respectively.
(b) Berry curvature distribution of the \(+i\) mirror sector.
(c) Ribbon spectrum showing in-gap edge states.
(d,e) Spatial distributions of the representative edge states marked by red circles and blue squares in (c).
The parameters are $t=1$, $t_{\rm so}=0.5$, and $t_{\perp}=0.4$.
}
\label{fig2}
\end{figure}

We first consider the nonmagnetic limit, {\({J_{\rm ex}}=0\)}.
As shown in Fig.~\ref{fig2}(a), an interlayer hybridization removes the Dirac crossings and opens an insulating gap.
To characterize the resulting phase, we use the mirror symmetry
\([H(\mathbf{k}),\mathcal{M}]=0\), where
{
\(\mathcal{M}=i\eta_x\tau_0s_z\) is the unitary mirror operator satisfying
\(\mathcal{M}^2=-1\), with eigenvalues \(\pm i\).
}
{
In the layer-spin basis
\(\{|1,\uparrow\rangle,|1,\downarrow\rangle,
|2,\uparrow\rangle,|2,\downarrow\rangle\}\),
the corresponding mirror eigenstates are
\begin{equation}
\begin{aligned}
|+,1\rangle
&=\frac{|1,\uparrow\rangle+|2,\uparrow\rangle}{\sqrt{2}},
&
|+,2\rangle
&=\frac{|1,\downarrow\rangle-|2,\downarrow\rangle}{\sqrt{2}},
\\
|-,1\rangle
&=\frac{|1,\downarrow\rangle+|2,\downarrow\rangle}{\sqrt{2}},
&
|-,2\rangle
&=\frac{|1,\uparrow\rangle-|2,\uparrow\rangle}{\sqrt{2}}.
\end{aligned}
\label{eq:mirror_basis}
\end{equation}
Here, the first two states have mirror eigenvalue \(+i\),
whereas the last two have mirror eigenvalue \(-i\).
By ordering these states as
\(\{|+,1\rangle,|+,2\rangle,|-,1\rangle,|-,2\rangle\}\),
the unitary transformation in the layer-spin subspace is
\begin{equation}
u_{\mathcal M}
=
\frac{1}{\sqrt{2}}
\begin{pmatrix}
1&0&0&1\\
0&1&1&0\\
1&0&0&-1\\
0&-1&1&0
\end{pmatrix}.
\label{eq:mirror_um}
\end{equation}
For the tensor-product basis
\(\eta\otimes\tau\otimes s\)
adopted in our model, the full transformation is
\begin{equation}
U_{\mathcal M}
=
\Pi^\dagger
(\tau_0\otimes u_{\mathcal M})
\Pi,
\label{eq:full_mirror_um}
\end{equation}
where \(\Pi\) reorders the basis into
\(\tau\otimes(\eta\otimes s)\).
}
The full Hamiltonian can therefore be block diagonalized as
\begin{equation}
U_{\mathcal M}^{\dagger}
H(\mathbf{k})
U_{\mathcal M}
=
H_+(\mathbf{k})
\oplus
H_-(\mathbf{k}).
\label{eq:mirror_decomp}
\end{equation}

{
To obtain the explicit sector Hamiltonians, we introduce Pauli
matrices \(\rho_i\) in the residual two-dimensional layer-spin
subspace of each mirror sector. Denoting by \(u_\pm\) the
two-column matrices formed by the corresponding mirror
eigenstates, the relevant operator projections are
\begin{equation}
\begin{aligned}
u_\pm^\dagger\eta_xu_\pm&=\rho_z,
&
u_\pm^\dagger\eta_zs_xu_\pm&=\rho_x,
\\
u_\pm^\dagger\eta_zs_yu_\pm&=\pm\rho_y,
&
u_\pm^\dagger\eta_0s_0u_\pm&=\rho_0.
\end{aligned}
\label{eq:mirror_operator_projection}
\end{equation}
The sublattice Pauli matrices \(\tau_i\) remain unchanged.
The same mirror decomposition also applies at finite {\(J_{\rm ex}\)}, yielding the following general sector Hamiltonians.
}

The two mirror-sector Hamiltonians are
\begin{equation}
\begin{aligned}
H_{\pm}(\mathbf{k})
=&\,
2t
\cos\frac{k_x}{2}
\cos\frac{k_y}{2}
\tau_x
+
t_{\perp}\rho_z
\\
&+
t_{\rm so}\tau_z
\left(
\pm\sin k_x\,\rho_y
-
\sin k_y\,\rho_x
\right)
\\
&+ {J_{\rm ex}} (\cos k_x-\cos k_y) \tau_z
\left(
\cos\theta\,\rho_x
\pm
\sin\theta\,\rho_y
\right).
\end{aligned}
\label{eq:Hpm}
\end{equation}
The two sectors correspond to the mirror eigenvalues \(+i\)
and \(-i\), respectively, and are exactly decoupled as a
consequence of mirror symmetry. They differ only in the
signs of their \(\rho_y\) components. Their Berry curvatures
and Chern numbers can therefore be calculated independently.

\begin{figure*}
  \centering
  \includegraphics[width=0.95\textwidth]{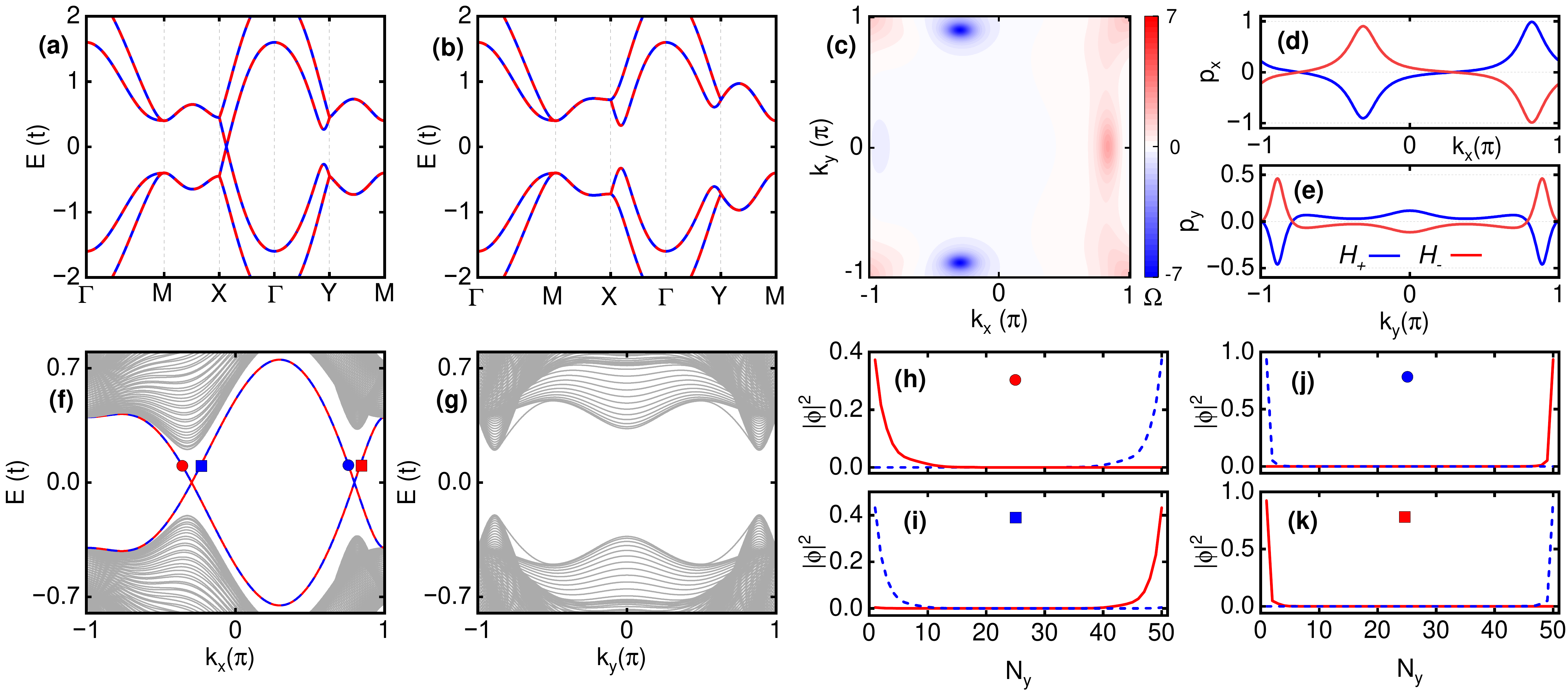}
  \caption{
(a,b) Bulk band structures for {$J_{\rm ex}=0.11$ and $J_{\rm ex}=0.3$}, respectively.
The red and blue curves denote the two mirror sectors with eigenvalues \(+i\) and \(-i\), respectively.
(c) Berry curvature distribution of the $+i$ mirror sector for {${\color{blue}J_{\rm ex}}=0.3$}.
(d,e) Berry curvature projected onto the \(k_x\) and \(k_y\) directions, respectively, with the blue and red curves denoting the \(H_+\) and \(H_-\) mirror sectors.
(f,g) Ribbon spectra for the \(x\)- and \(y\)-oriented geometries, respectively.
(h--k) Spatial distributions of the representative in-gap states marked in (f).
The parameters are $t=1$, $t_{\rm so}=0.5$, and $t_{\perp}=0.4$, with {$J_{\rm ex}=0.3$} for (b--k).
}
\label{fig3}
\end{figure*}

For {${J_{\rm ex}}$}=0, the bulk spectrum of either mirror sector is
\begin{equation}
E_{\lambda,\nu}(\mathbf{k})
=
\nu
\sqrt{
t_{\rm so}^{\,2}
\left(
\sin^2 k_x+\sin^2 k_y
\right)
+
\left[
f(\mathbf{k})+\lambda t_{\perp}
\right]^2
},
\label{eq:bulk_spectrum}
\end{equation}
where
\(f(\mathbf{k})=
2t\cos(k_x/2)\cos(k_y/2)\)
and \(\lambda,\nu=\pm1\).
A band closing requires
\(\sin k_x=\sin k_y=0\) and
\(f(\mathbf{k})+\lambda t_{\perp}=0\).
Thus, a finite \(t_{\perp}\) gaps the Dirac points at \(X\), \(Y\), and \(M\), opening a gap of \(2|t_{\perp}|\) at these momenta.
For \(0<|t_{\perp}|<2|t|\), no additional gap closing occurs, and the system is insulating throughout the Brillouin zone.
%The derivation of Eq.~\eqref{eq:bulk_spectrum} is provided in Sec.~II of the Supplemental Material~\cite{SM2026}.

The topology of each mirror sector is characterized by
\begin{equation}
{\mathcal C}_{\pm}
=
\frac{1}{2\pi}
\sum_{n\in{\rm occ}}
\int_{\rm BZ}
d^2k\,
\Omega_{n,\pm}(\mathbf{k}),
\label{eq:Cpm}
\end{equation}
where \(\Omega_{n,\pm}(\mathbf{k})\) denotes the Berry curvature of the
\(n\)th occupied band in the corresponding mirror sector
~\cite{Thouless1982,Fukui2005,Xiao2010}.
The combined \(\mathcal{PT}\) symmetry relates the two mirror sectors and enforces opposite sector Chern numbers.
For the parameters used in Fig.~\ref{fig2}, we obtain
\(\mathcal C_\pm=\mp1\), so that the total Chern number vanishes while the mirror Chern number~\cite{Antonenko2025,Teo2008}
\[
\mathcal C_{\mathcal M}
=
(\mathcal C_+-\mathcal C_-)/2
\]
has magnitude
\(|\mathcal C_{\mathcal M}|=1\).
For \({J_{\rm ex}}=0\), the opposite mirror-sector Chern numbers characterize the conventional quantum spin Hall phase.
For finite {${J_{\rm ex}}$}, the conventional time-reversal \(\mathbb{Z}_2\) invariant is no longer applicable.
The boundary properties are instead characterized by the mirror-sector Chern numbers and momentum-resolved Berry curvature.

Figure~\ref{fig2}(b) displays the Berry curvature of the \(+\) mirror sector, while the opposite sector carries the \(\mathcal{PT}\)-related opposite distribution.
Consistent with \(|{\mathcal C}_{\mathcal M}|=1\), the ribbon spectrum calculated along the \(k_x\) direction in Fig.~\ref{fig2}(c) exhibits a pair of counterpropagating edge modes traversing the bulk gap.
The orthogonal \(y\)-oriented ribbon supports equivalent helical edge states, reflecting the orientation-independent boundary response of the quantum spin Hall phase.
Their spatial distributions in Figs.~\ref{fig2}(d) and \ref{fig2}(e) are localized at opposite boundaries, confirming their helical edge character.

\section{{Staggered-exchange-induced topological reconstruction}}

We next turn on the {\(d\)-wave momentum-dependent staggered exchange field associated with hidden \(d\)-wave spin polarization}.
Since the full Hamiltonian remains invariant under the mirror symmetry {\(\mathcal{M}=i\eta_x\tau_0s_z\)}, the decomposition in Eq.~\eqref{eq:mirror_decomp} remains valid for finite {\({J_{\rm ex}}\)}, allowing the topological evolution to be analyzed independently within each mirror sector.
Meanwhile, the preserved \(\mathcal{PT}\) symmetry enforces a doubly degenerate bulk spectrum at each momentum without conventional spin splitting.
As shown in Figs.~\ref{fig3}(a) and \ref{fig3}(b), increasing {\({J_{\rm ex}}\)} closes the bulk gap at momenta between the \(X\) and \(\Gamma\) points and subsequently reopens it.
Across this transition, the mirror-sector Chern numbers change from \(\mathcal{C}_{\pm}=\mp1\) to \(\mathcal{C}_{\pm}=0\), signaling a staggered-exchange-induced reconstruction of the mirror-sector topology.

Despite the vanishing sector Chern numbers, the Berry curvature remains strongly structured in momentum space.
In this regime, the orientation-selective boundary response is not associated with a nonzero global bulk invariant.
Instead, it is understood from the momentum-space distribution of the mirror-sector Berry curvature.
Figure~\ref{fig3}(c) shows the occupied-band Berry curvature of the \(H_+\) mirror sector,
\(
\Omega_{+}(\mathbf{k})
=
\sum_{n\in{\rm occ}}\Omega_{n,+}(\mathbf{k})
\),
which exhibits pronounced sign-changing regions. The \(H_-\) sector
has the opposite Berry-curvature distribution because
\(\mathcal{PT}\) exchanges the two mirror sectors and enforces
\(
\Omega_{-}(\mathbf{k})=-\Omega_{+}(\mathbf{k})
\).
To expose the boundary dependence of the reconstructed Berry curvature,
we define the projected Berry curvature along the conserved boundary
momentum as
\begin{equation}
P_{\alpha}(k_{\alpha})
=
\int_{-\pi}^{\pi}
\frac{dk_{\beta}}{2\pi}
\Omega_{+}(k_x,k_y),
\quad
\alpha\neq\beta\in\{x,y\},
\label{eq:projected_BC}
\end{equation}
where \(k_{\alpha}\) and \(k_{\beta}\) denote the momenta parallel and
perpendicular to the boundary, respectively.
As shown in Figs.~\ref{fig3}(d) and \ref{fig3}(e), the \(k_x\)-resolved
projection \(P_x(k_x)\) clearly separates the positive and negative
Berry-curvature contributions in momentum space. In contrast, the
\(k_y\)-resolved projection \(P_y(k_y)\) contains overlapping
contributions of opposite sign at the same boundary momenta, leading to
substantial cancellation.

\begin{figure}[t]
\centering
\includegraphics[width=0.48\textwidth]{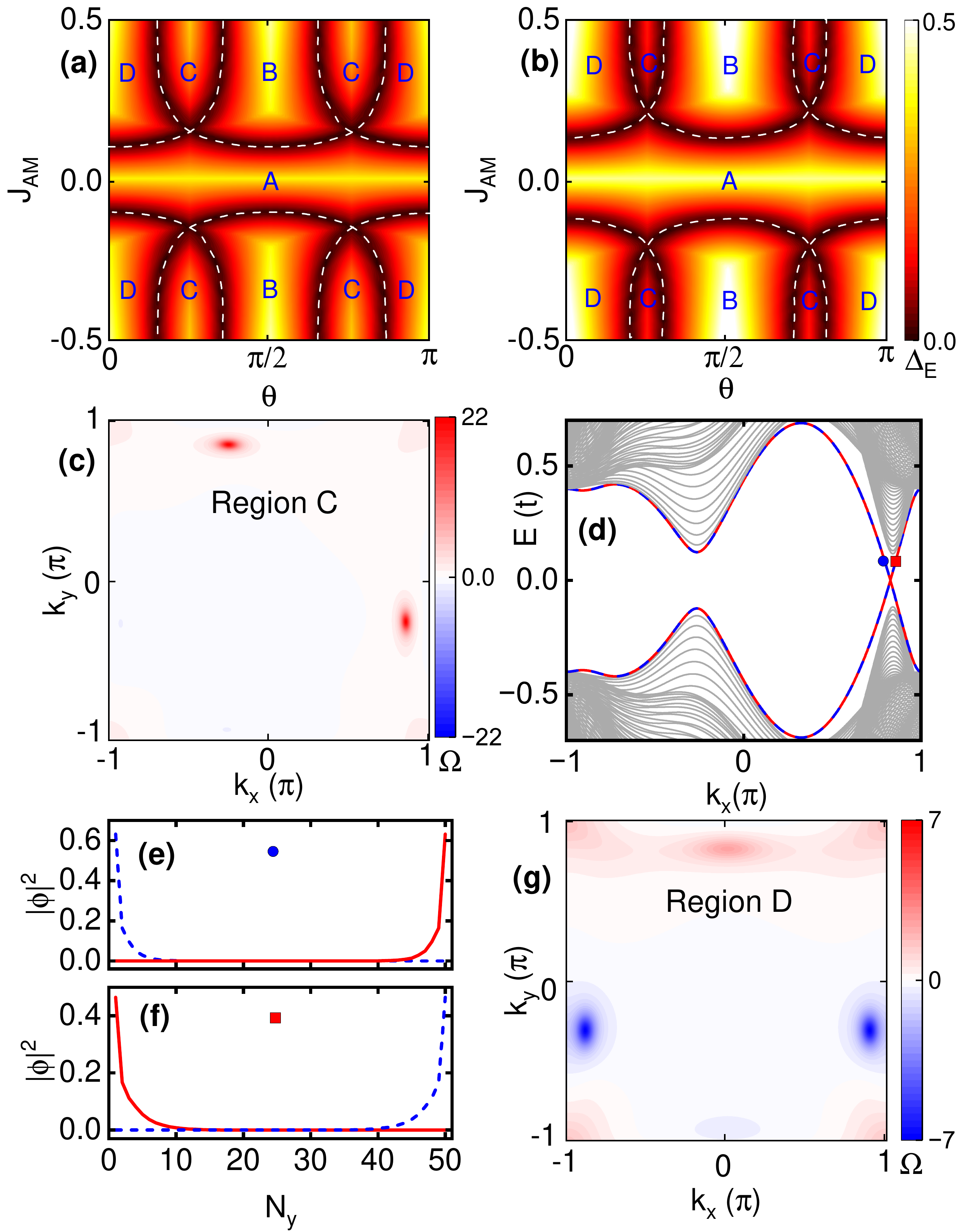}
\caption{
(a,b) Bulk gap $\Delta$ in the $(\theta,{J_{\rm ex}})$ plane for $t_{\perp}=0.4$ and $t_{\perp}=0.6$, respectively.
White dashed lines indicate the phase boundaries.
(c,g) Berry curvature distributions of the $H_+$ mirror sector in Regions C and D, respectively.
(d) Ribbon spectrum for periodic boundary conditions along $x$ and open boundary conditions along $y$ in Region C.
Red and blue curves represent the two mirror sectors.
(e,f) Spatial probability distributions of the two representative in-gap states marked in (d).
The parameters are $t=1$, $t_{\rm so}=0.5$, $t_{\perp}=0.4$, and $J_{\rm ex}=0.3$ for (c--g).
}
\label{fig4}
\end{figure}

This anisotropy is directly manifested in the ribbon spectra.
For a ribbon periodic along \(x\) and open along \(y\), Fig.~\ref{fig3}(f) exhibits two distinct pairs of counterpropagating in-gap edge branches centered at different boundary momenta. By contrast, the orthogonal ribbon in Fig.~\ref{fig3}(g), which is periodic along \(y\) and open along \(x\), does not host corresponding in-gap boundary modes. The spatial distributions in Figs.~\ref{fig3}(h--k), selected from the two edge-state pairs, are sharply localized at the ribbon boundaries, with the partner states residing on opposite edges.
These results establish an orientation-selective boundary regime in which two helical edge-state pairs survive only for the \(x\)-oriented boundary.

The detached edge branches in Fig.~\ref{fig3}(f) exhibit a spectral structure reminiscent of the floating edge bands reported in Ref.~\cite{Li2025FEB}.
In that work, floating edge bands emerge in a spin-conserving Bernevig-Hughes-Zhang model subject to out-of-plane $d$-wave altermagnetic and Zeeman fields.
Their topological characterization relies on the winding numbers of the effective one-dimensional Hamiltonians, where an emergent chiral symmetry is present.

In contrast, our system realizes a distinct boundary response in a $\mathcal{PT}$-symmetric antiferromagnetic bilayer with hidden $d$-wave spin polarization.
The preserved $\mathcal{PT}$ symmetry enforces twofold degeneracy of the edge states at every edge momentum, with the degenerate partners localized on opposite edges.
Moreover, the anisotropic distribution of the mirror-sector Berry curvature produces inequivalent boundary responses along orthogonal directions, even when the mirror-sector Chern numbers vanish.

To clarify how the {orientation and strength of the $d$-wave staggered exchange field} control the phase evolution, we calculate the bulk gap in the \((\theta, {{J_{\rm ex}}})\) plane. Figures~\ref{fig4}(a) and \ref{fig4}(b) show the results for interlayer hybridization strength \(t_{\perp}=0.4\) and \(0.6\), respectively. The white dashed curves mark the gap-closing boundaries and separate four distinct types of gapped phases, labeled A, B, C, and D. Increasing \(t_{\perp}\) shifts these boundaries and changes the stability ranges of the phases without altering their overall sequence.

Region A is the coupling-induced quantum spin Hall phase with $\mathcal{C}_{\pm}=\mp1$. Increasing ${J_{\rm ex}}$ drives the system into Region B, where $\mathcal{C}_{\pm}=0$ but the mirror-sector Berry curvature remains strongly anisotropic, supporting the $x$-oriented helical edge channels discussed in Fig.~\ref{fig3}.
Rotating the in-plane Néel vector toward $\theta=\pi/4$ produces Region C, where the gap closes at two symmetry-related momenta near $X$ and $Y$ and reopens with reversed sector Chern numbers, $\mathcal{C}_{\pm}=\pm1$. Figure~\ref{fig4}(c) shows the corresponding Berry-curvature distribution of the $H_+$ mirror sector.

To further characterize the boundary properties of Region C, we calculate the spectrum of a ribbon that is periodic along $x$ and open along $y$, as shown in Fig.~\ref{fig4}(d). The spectrum exhibits counterpropagating in-gap edge branches connecting the valence and conduction continua. The red and blue curves denote states belonging to the two opposite mirror sectors. The spatial probability distributions of the representative in-gap states marked in Fig.~\ref{fig4}(d) are presented in Figs.~\ref{fig4}(e) and \ref{fig4}(f), respectively. These states are localized at opposite ribbon boundaries, confirming their edge-state character. Together with the nonzero mirror-sector Chern numbers, these results establish the topological boundary character of Region C.

\begin{figure*}[t]
\centering
\includegraphics[width=\textwidth]{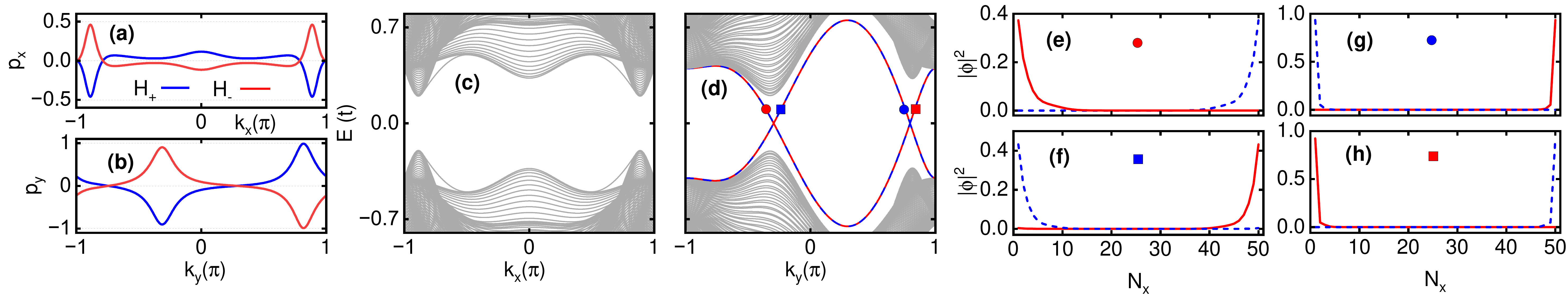}
\caption{
Boundary characterization of Region D at {${J_{\rm ex}}=0.3$} and $\theta=0$. (a,b) Berry curvatures of the two mirror sectors projected onto $k_x$ and $k_y$, respectively. The blue and red curves correspond to the $H_+$ and $H_-$ sectors.
(c,d) Spectra of ribbons periodic along $x$ and $y$, respectively.
(e--h) Spatial probability distributions of the representative states marked in (d), showing localization at opposite ribbon boundaries. The parameters are $t=1$, $t_{\rm so}=0.5$, and $t_{\perp}=0.4$.
}
\label{fig5}
\end{figure*}

A further rotation toward the $x$ direction leads to Region D. Although $\mathcal{C}_{\pm}=0$, the Berry curvature remains anisotropic, as shown in Fig.~\ref{fig4}(g), and the preferred boundary orientation is exchanged relative to Region B.
To further examine the boundary response of Region D, we calculate the mirror-sector Berry curvature projections, ribbon spectra, and real-space wave-function distributions. Figures~\ref{fig5}(a) and \ref{fig5}(b) show the Berry curvatures of the two mirror sectors projected onto $k_x$ and $k_y$, respectively. The blue and red curves correspond to the $H_+$ and $H_-$ sectors. Compared with Region B, the dominant Berry-curvature weight is redistributed between the two boundary momenta, revealing a complementary momentum-space distribution.

The corresponding ribbon spectra are presented in Figs.~\ref{fig5}(c) and \ref{fig5}(d). The $x$-oriented ribbon does not exhibit the corresponding in-gap boundary branches, whereas the $y$-oriented ribbon supports two pairs of counterpropagating edge states within the bulk gap. The spatial probability distributions of the representative states marked in Fig.~\ref{fig5}(d) are shown in Figs.~\ref{fig5}(e)--\ref{fig5}(h). These states are sharply localized at opposite ribbon boundaries, confirming their edge-state character.

Region D therefore exhibits a boundary response complementary to that of Region B. Despite having vanishing mirror-sector Chern numbers, the anisotropic Berry-curvature distribution is accompanied by a pronounced orientation dependence of the helical boundary states.
The phase diagram therefore shows that the {orientation of the in-plane Néel vector}
controls both the mirror-sector topology and the preferred direction of helical edge transport, whereas the interlayer coupling determines the extent of the corresponding parameter regions.

\section{Symmetry protection of the boundary-state crossings}

The anisotropic mirror-sector Berry-curvature distributions discussed above characterize the momentum-space origin of the orientation-dependent boundary response. However, the stability of the boundary-state crossings against symmetry-allowed perturbations requires further examination.
In particular, we investigate the symmetry protection of the helical boundary states in Region B, where the mirror-sector Chern numbers vanish.

The relevant crystalline symmetry is the mirror symmetry $\mathcal{M}$, which commutes with the Hamiltonian and is preserved in the $x$-oriented ribbon geometry. Consequently, the Hamiltonian can be decomposed into two mirror sectors with eigenvalues $\pm i$. Importantly, the mirror symmetry distinguishes the two symmetry sectors without lifting their energy degeneracy. Since $\mathcal{PT}$ is antiunitary, leaves momentum invariant, and satisfies $(\mathcal{PT})^2=-1$, it maps the two mirror sectors onto each other and enforces Kramers degeneracy at every momentum. Thus, $\mathcal{PT}$ relates the two mirror sectors, whereas $\mathcal{M}$ prevents boundary states belonging to opposite mirror sectors from hybridizing. The latter therefore provides the crystalline symmetry protection of the boundary-state crossings.

We also identify a unitary chiral symmetry of the Hamiltonian,
\begin{equation}
\Gamma=\eta_y\tau_zs_0,
\qquad
\{\Gamma,H(\mathbf{k})\}=0.
\end{equation}
For the $x$-oriented ribbon, the conserved momentum $k_x$ allows the system to be viewed as a family of one-dimensional Hamiltonians along the open $y$ direction. Both mirror and chiral symmetries can therefore be examined within this one-dimensional description. To distinguish their respective roles in protecting the boundary states, we systematically investigate four types of perturbations, covering all combinations of preserving or breaking these two symmetries.

Specifically, we introduce
\begin{equation}
\begin{aligned}
V_1&=\lambda_{\mathrm{mix}}\eta_z\tau_0s_x,\qquad
V_2=\delta_{\mathrm{br}}\eta_0\tau_ys_x,\\
V_3&=\delta_{\Gamma}\eta_0\tau_zs_0,\qquad
V_4=\delta_{\Gamma\mathcal{M}}\eta_z\tau_ys_0. \label{aEq14}
\end{aligned}
\end{equation}
Here, $V_1$ describes a layer-dependent spin-mixing perturbation with opposite signs in the two layers, while $V_2$ represents a spin-dependent inter-sublattice hybridization. $V_3$ corresponds to a sublattice-staggered onsite potential,
and $V_4$ describes a layer-dependent, spin-independent inter-sublattice hybridization.
All four perturbations preserve $\mathcal{PT}$ symmetry. Their transformation properties under $\Gamma$ and $\mathcal{M}$ are summarized as
\begin{equation}
\begin{aligned}
\{\Gamma,V_1\}&=0, \qquad&
[\mathcal{M},V_1]&=0,\\
\{\Gamma,V_2\}&=0, &
\{\mathcal{M},V_2\}&=0,\\
[\Gamma,V_3]&=0, &
[\mathcal{M},V_3]&=0,\\
[\Gamma,V_4]&=0, &
\{\mathcal{M},V_4\}&=0. 
\end{aligned}
\end{equation}
Accordingly, $V_1$ preserves both chiral and mirror symmetries, $V_2$ preserves chiral symmetry but breaks mirror symmetry, $V_3$ breaks chiral symmetry but preserves mirror symmetry, and $V_4$ breaks both symmetries.

\begin{figure}[t]
\centering
\includegraphics[width=0.46\textwidth]{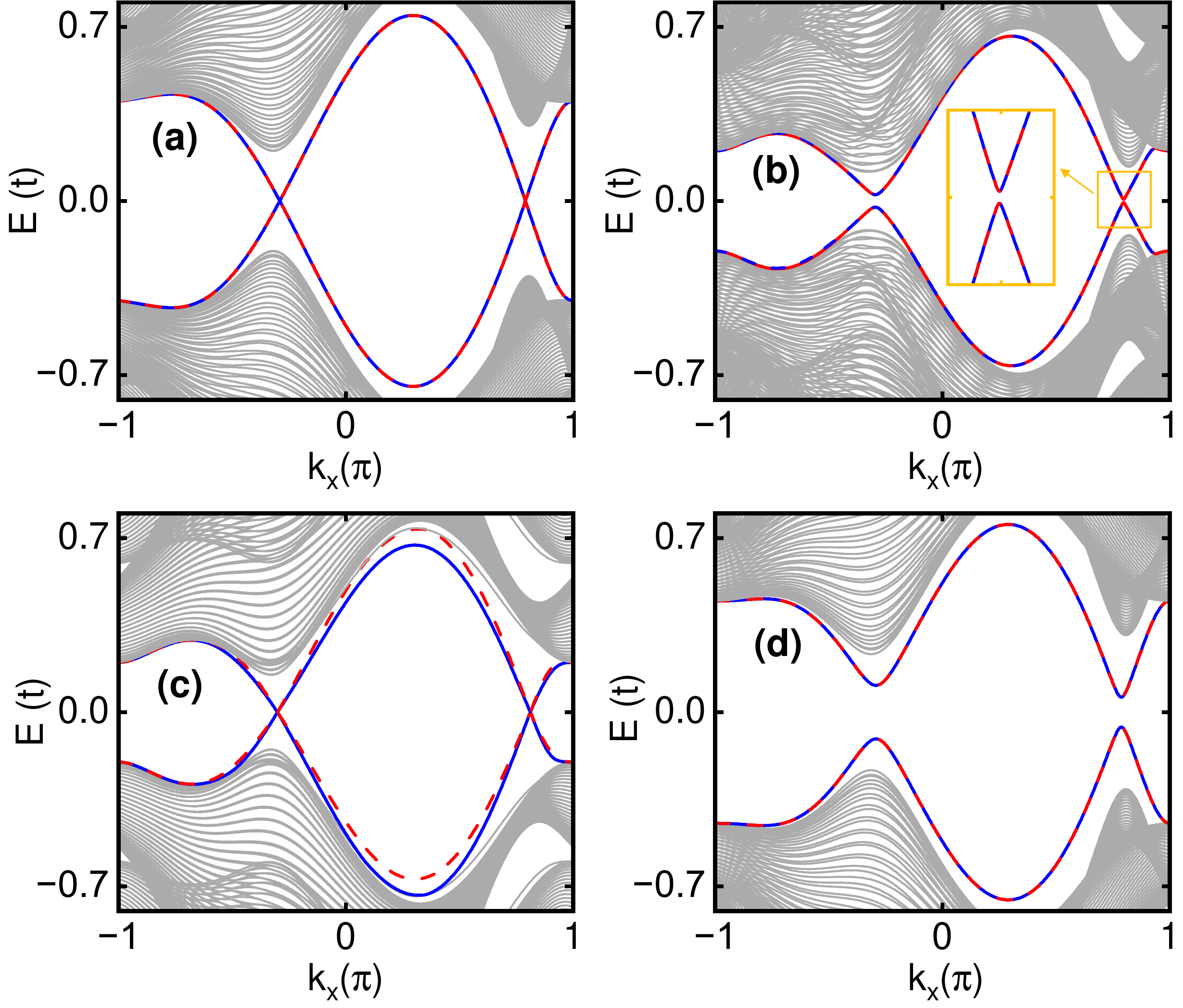}
\caption{
 Panels (a)-(d) display the ribbon energy spectra of the
$x$-oriented ribbon geometry for the four perturbations $V_1$, $V_2$, $V_3$, and $V_4$
defined in Eq.~(\ref{aEq14}), respectively.
(a) both $\Gamma$ and $\mathcal{M}$ are preserved;
(b) $\Gamma$ is preserved and $\mathcal{M}$ is broken, with the inset showing an enlarged view of the region enclosed by the orange rectangle;
(c) $\Gamma$ is broken and $\mathcal{M}$ is preserved;
(d) both symmetries are broken.
The gray curves represent all calculated bands, while the red and blue curves denote the edge-localized states. All four perturbations preserve $\mathcal{PT}$ symmetry.
The parameters are $t=1$, $t_{\rm so}=0.5$, $t_{\perp}=0.4$, ${J_{\rm ex}}=0.3$, and $\theta=\pi/2$. The perturbation strengths are $\lambda_{\mathrm{mix}}=\delta_{\mathrm{br}}=\delta_{\Gamma}=\delta_{\Gamma\mathcal{M}}=0.2$, and the ribbon width is $N_y=50$.
}
\label{fig:symmetry}
\end{figure}

The corresponding ribbon energy spectra are presented in Fig.~\ref{fig:symmetry}.
As shown in Fig.~\ref{fig:symmetry}(a), the boundary-state crossings remain gapless when both symmetries are preserved, even in the presence of the spin-mixing perturbation $V_1$. This result demonstrates that spin conservation is not required for the protection of the boundary states. When chiral symmetry is preserved but mirror symmetry is broken by $V_2$, gaps open at both boundary-state crossings, as shown in Fig.~\ref{fig:symmetry}(b). Although the gap magnitudes differ, the enlarged view in the inset of Fig.~\ref{fig:symmetry}(b) confirms that the smaller gap is also finite. Conversely, when chiral symmetry is broken while mirror symmetry remains intact, the boundary-state crossings remain gapless, as demonstrated in Fig.~\ref{fig:symmetry}(c). Finally, breaking both symmetries with $V_4$ opens gaps at both crossings, as shown in Fig.~\ref{fig:symmetry}(d).

These four results establish that mirror symmetry is essential for protecting the boundary-state crossings, whereas chiral symmetry is neither necessary nor sufficient. The crossings persist when chiral symmetry is broken [Fig.~\ref{fig:symmetry}(c)], but become gapped when mirror symmetry is broken despite the preservation of chiral symmetry [Fig.~\ref{fig:symmetry}(b)]. Furthermore, the gap openings in Figs.~\ref{fig:symmetry}(b) and \ref{fig:symmetry}(d), despite the preservation of $\mathcal{PT}$ symmetry, demonstrate that $\mathcal{PT}$-enforced Kramers degeneracy alone cannot prevent the hybridization of distinct boundary-state branches, although the bulk bands remain doubly degenerate. Taken together, these results clarify the distinct roles of the anisotropic mirror-sector Berry-curvature distributions, which characterize the bulk geometric origin of the orientation-dependent boundary response, and mirror symmetry $\mathcal{M}$, which protects the boundary-state crossings against hybridization.

\section{Transport signatures}

\begin{figure}
\centering
\includegraphics[width=8.4 cm]{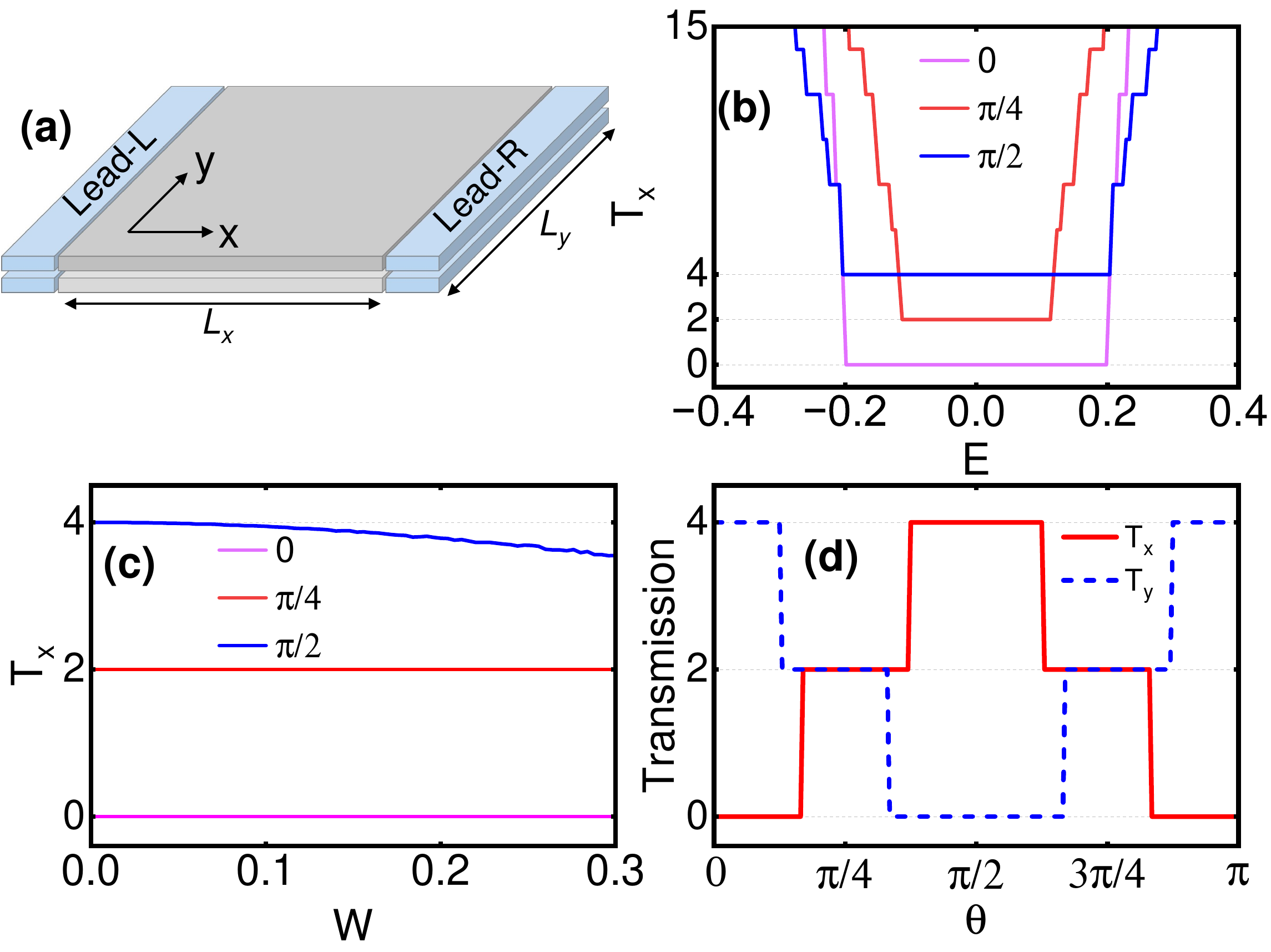}
\caption{
(a) Schematic illustration of the $x$-oriented transport setup.
(b) Transmission coefficient $T_x$ versus Fermi energy for different in-plane Néel-vector orientations.
(c) Disorder dependence of $T_x$ at fixed $E_F=0.01$.
(d) Orientation-dependent transmissions $T_x$ and $T_y$ at fixed $E_F=0.01$.
The parameters are $t=1$, $t_{\rm so}=0.5$, $t_{\perp}=0.4$, {${J_{\rm ex}}=0.3$}, and $L_x=L_y=50$.
}
\label{fig6}
\end{figure}

We finally examine the transport consequence of the orientation-selective edge states using a two-terminal Landauer--B\"uttiker setup~\cite{Landauer1957IBM,Buttiker1986PRL,FisherLee1981PRB}.
As illustrated in Fig.~\ref{fig6}(a), the central region is connected to two semi-infinite leads along the \(x\)-direction, defining the transmission \(T_x(E)\). The orthogonal transmission \(T_y(E)\) is obtained by rotating the lead configuration by \(90^\circ\).
The leads are described by the same tight-binding model as the central region to ensure continuous boundary-channel matching.

The energy-dependent transmission coefficient \(T(E)\) is evaluated from
\cite{Sun2009}
\begin{equation}
T(E)
=
{\rm Tr}
\left[
\Gamma_{\rm L}(E)
G^{r}(E)
\Gamma_{\rm R}(E)
G^{a}(E)
\right],
\label{eq:transmission}
\end{equation}
where
\begin{equation}
\begin{aligned}
G^{r}(E)
&=
\left[
(E+i0^+)I-H_{\rm C}
-\Sigma_{\rm L}^{r}(E)
-\Sigma_{\rm R}^{r}(E)
\right]^{-1},
\\
\Gamma_{\alpha}(E)
&=
i\left[
\Sigma_{\alpha}^{r}(E)
-\Sigma_{\alpha}^{a}(E)
\right],
\quad
\alpha={\rm L,R}.
\end{aligned}
\label{eq:transport_green}
\end{equation}
Here, \(H_{\rm C}\) is the Hamiltonian of the central region, \(G^{a}=(G^{r})^{\dagger}\), and \(\Sigma_{\alpha}^{r,a}\) are the lead self-energies obtained from the corresponding surface Green functions~\cite{Lee1981PRB}.
At zero temperature, the two-terminal conductance is \(G=(e^2/h)T(E_F)\), where \(E_F\) is the Fermi energy.

Figure~\ref{fig6}(b) shows the transmission \(T_x(E)\) for representative in-plane Néel-vector orientations. The transmission plateaus inside the bulk gap directly reflect the number of propagating edge channels along the transport direction.
For \(\theta=0\), the absence of \(x\)-oriented boundary states within the bulk gap leads to a vanishing in-gap transmission.
In contrast, \(\theta=\pi/4\) and \(\theta=\pi/2\) exhibit plateaus of approximately \(2\) and \(4\), corresponding to one and two pairs of counterpropagating edge channels, respectively. These transport signatures are consistent with the boundary spectra discussed above.

To examine the stability of the edge transport, we introduce onsite
disorder in the central region,
\begin{equation}
H_{\rm dis}
=
\sum_{j,\mu}
w_{j\mu}
c_{j\mu}^{\dagger}c_{j\mu},
\quad
w_{j\mu}\in[-W/2,W/2],
\label{eq:onsite_disorder}
\end{equation}
where \(j\) labels the unit cell, \(\mu\) denotes the internal layer, sublattice, and spin degrees of freedom, and \(W\) is the disorder strength.
As shown in Fig.~\ref{fig6}(c), the transmission in Region C,
characterized by \(\mathcal C_\pm=\pm1\), remains nearly quantized over
the considered disorder range, whereas the orientation-selective edge
transport at \(\theta=\pi/2\) decreases moderately but retains a sizable
conducting channel.
These results demonstrate that both the Region-C edge channels and the orientation-selective channels remain robust against moderate onsite disorder with a strength comparable to the bulk gap, although the latter exhibit a moderate reduction in transmission.

We finally rotate the in-plane Néel vector of the exchange field and calculate the transmissions along both crystalline directions. As shown in Fig.~\ref{fig6}(d), \(T_x\) and \(T_y\) display complementary angular dependences: the conducting direction switches from one crystalline axis to the orthogonal axis as the Néel-vector orientation is varied. This electrically demonstrates the magnetic control of the preferred edge transport direction arising from the momentum-space Berry-curvature reconstruction.

\section{Conclusion}

We have demonstrated that {the $d$-wave staggered exchange field in a $\mathcal{PT}$-symmetric antiferromagnet with hidden $d$-wave spin polarization enables orientation-selective helical edge states} in a bilayer of coupled Dirac semimetals. Interlayer hybridization first gaps the parent Dirac spectrum and produces a mirror sector quantum spin Hall phase.
{The $d$-wave momentum-dependent staggered exchange field then drives} a mirror sector topological transition and redistributes the Berry curvature anisotropically in momentum space, while preserving the \(\mathcal{PT}\)-protected bulk double degeneracy. Even after the sector Chern numbers vanish, the inequivalent Berry curvature projections onto orthogonal boundary momenta yield complementary edge responses, allowing the preferred direction of helical transport to be switched by rotating the in-plane Néel vector. Our results establish momentum space Berry curvature reconstruction as a route to reconfigurable boundary transport in {antiferromagnets with hidden $d$-wave spin polarization}.

\section*{Acknowledgments}

This work was financially supported by the National Key R and D Program of China (Grant No. 2024YFA1409002),
the National Natural Science Foundation of China (Grants No. 12074097, No.  12374034, No.  12547169, and No. 12447147),
the Quantum Science and Technology-National Science and Technology Major Project (Grant No. 2021ZD0302403),
Natural Science Foundation of Hebei Province (Grant No. A2024205025),
and the China Postdoctoral Science Foundation (Grant No. 2024M760070).
We also acknowledge the High-performance Computing Platform of Peking University for providing computational resources.

\end{document}